%% file: main.tex
\documentclass[letterpaper,journal,twoside]{IEEEtran}
\ifdefined\pdfminorversion\pdfminorversion=7\fi
\usepackage{amsmath,amsfonts,amssymb}
\usepackage{algorithm}
\usepackage{algpseudocode}
\usepackage{array,booktabs,multirow}
\usepackage{graphicx}
\usepackage{cite}
\usepackage{xcolor}
\usepackage{stfloats}
\usepackage{orcidlink}
\newtheorem{property}{Property}
\usepackage{url}
\usepackage{hyperref}
\usepackage{xurl}
\usepackage{eso-pic}
\hypersetup{colorlinks=true,citecolor=blue,linkcolor=blue,urlcolor=black}
\graphicspath{{figs/}}
\hypersetup{pdftitle={SPLICE-Ptycho: Saturation-Aware Partitioned Lag--Intensity Correlation Encoding for Ptychographic Image Reconstruction}}
\begin{document}

\title{SPLICE-Ptycho: Saturation-Aware Partitioned Lag--Intensity Correlation Encoding for Ptychographic Image Reconstruction}

\author{Carson Yu Liu$^{\orcidlink{0000-0002-7325-5763}}$%
, Jun Cheng$^{\orcidlink{0000-0003-1786-6188}}$,~\IEEEmembership{Senior Member,~IEEE,} and~Steve F. Shu$^{\orcidlink{0000-0003-1581-4405}}$,~\IEEEmembership{Senior Member,~IEEE}
\thanks{
Carson Yu Liu is with the School of Electrical and Computer Engineering, The University of Sydney, Camperdown, NSW 2006, Australia (e-mail:
\href{mailto:carson.liu@sydney.edu.au}{carson.liu@sydney.edu.au}).

Jun Cheng is with the Institute of Advanced Intelligence and Computing, Agency for
Science, Technology and Research (A$\ast$STAR), Singapore 138632 (e-mail:
\href{mailto:cheng_jun@a-star.edu.sg}{cheng\_jun@a-star.edu.sg}).

Steve F. Shu is with the School of Electrical and Computer Engineering, The University of Sydney, Camperdown, NSW 2006, Australia (e-mail:
\href{mailto:steve.shu@sydney.edu.au}{steve.shu@sydney.edu.au}).

}
\thanks{\textit{(Corresponding author: Steve F. Shu.)}}
}
\markboth{IEEE Transactions on Image Processing,~Vol.~XX, No.~X, 2026}{Liu \MakeLowercase{\textit{et al.}}: SPLICE-Ptycho: Saturation-Aware Partitioned Lag--Intensity Correlation Encoding for Ptychographic Image Reconstruction}
\AddToShipoutPictureFG*{\AtPageUpperLeft{\raisebox{-0.30in}{\makebox[\paperwidth]{\parbox{7in}{\centering\scriptsize
This work has been submitted to the IEEE for possible publication. Copyright may be transferred without notice, after which this version may no longer be accessible.}}}}}
\maketitle

\begin{abstract}
Direct ptychographic networks commonly treat each diffraction pattern as an image. They receive raw counts, or counts under one global intensity transform, on a single intensity scale. A diffraction pattern, however, is a reciprocal-space measurement. Its detector position encodes the scattering angle, and its inverse Fourier transform is the exit-wave autocorrelation. Its weak high-angle scattering is also orders of magnitude less intense than its bright central disk. To exploit this structure, we introduce SPLICE-Ptycho, a reconstruction network built on Saturation-Aware Partitioned Lag--Intensity Correlation Encoding (SPLICE). SPLICE organizes each pattern into learned scattering bands, defined by three learnable centrosymmetric virtual detectors. Each band yields an intensity view with its own gain and smooth saturation. It also yields two lag views, the even and odd components of its band-filtered autocorrelation, computed without a probe estimate. The odd component encodes diffraction asymmetry, and its gradient at zero lag is proportional to the first moment of the band-weighted intensity. On a common PtychoNN backbone, SPLICE outperforms two image-space high-dynamic-range front ends at test doses down to 2\% of full dose. On simulated data, SPLICE-Ptycho improves per-patch structural similarity index (SSIM) by 13.97\% in amplitude and 18.44\% in phase over the strongest of four direct reconstruction methods. On three real-world X-ray scans, each trained and tested separately, it outperforms all four methods. Its stitched amplitude SSIM improves by 13.91\% and 10.24\% on two of these scans. The code is available at \url{https://github.com/carson-liu/SPLICE-Ptycho}.
\end{abstract}


\section{Introduction}
\label{sec:intro}

\IEEEPARstart{P}{tychography} recovers the amplitude and phase of a specimen from far-field diffraction patterns recorded at overlapping scan positions~\cite{Rodenburg2004}. Its applications include high-resolution imaging in materials science, biology, and semiconductor metrology~\cite{Pfeiffer2017}. Iterative solvers such as the extended ptychographic iterative engine~\cite{Maiden2009} and the difference map~\cite{Thibault2008} can require careful initialization and many iterations, particularly when data quality is limited~\cite{Dong2023}. Direct neural reconstruction avoids iterative optimization by mapping each diffraction pattern to its amplitude and phase patch in one forward pass~\cite{Cherukara2018,Cherukara2020,Babu2023,Chang2023,Pan2023,Yue2025}. What such a network can recover depends first on how the pattern is represented at its input.

The direct methods compared in this study differ in architecture but treat the diffraction pattern as an image at the input. It enters as raw counts or as counts under one pointwise transform, so every detector position receives the same intensity response and one intensity scale must suit the whole frame. This input ignores two properties of a diffraction pattern.

Each detector pixel records scattering at one angle, and different angles carry very different signals. In the simulated data of this study, a central disk of radius 1.5 pixels contains 90\% of the energy of the mean training pattern. Pixels inside the disk are more than two orders of magnitude brighter than the nonzero pixels outside it, and 80\% of the outer pixels record no count. The weak outer signal carries the high-angle scattering that encodes fine object structure, yet when the patterns are divided by the dataset maximum, 96\% of the input values fall below $10^{-3}$. A global pointwise transform cannot serve both regions, because it cannot assign different responses to the same count in different scattering bands. A logarithm or power law changes intensity ratios throughout the pattern, and a linear gain high enough to raise the outer signal saturates the central disk. In our experiments, the logarithm raises per-patch phase structural similarity index (SSIM) over linear counts by 2.38 points on simulated data but lowers it by 16.16 points on a real-world scan (Section~\ref{sec:res_ablation}). Learnable high-dynamic-range (HDR) front ends for RAW images~\cite{Chen2026TAISP,Li2025SceneTMO} stay close to or below raw counts on the same scan (Section~\ref{sec:res_hdr}). Multi-exposure acquisition~\cite{Kodgirwar2024} and models of saturated pixels~\cite{Ruan2026} address related problems under different measurement assumptions. A diffraction representation therefore needs an intensity response that depends on where a count is recorded.

The structure of a diffraction pattern also differs from that of an image. Its inverse Fourier transform is the exit-wave autocorrelation, which gathers the interference information of the entire measurement into one map. The central disk dominates this map as well: on our training patterns, the outer scattering contributes at most 0.006\% of the even and 0.05\% of the odd energy of the full-pattern lag map (Section~\ref{sec:lag}). In a full-pattern autocorrelation, the weak outer-band contributions are therefore superposed on the dominant central-band correlations.

We therefore organize each diffraction pattern into learned scattering bands before encoding it. We propose SPLICE-Ptycho, built on Saturation-Aware Partitioned Lag--Intensity Correlation Encoding (SPLICE). Three soft virtual detectors, whose edges and shape are learned end to end, partition the pattern, building on virtual detectors used in four-dimensional scanning transmission electron microscopy (4D-STEM)~\cite{Ophus2019,Savitzky2021}. The same partition serves two paths. In the intensity path, each band has a learnable gain and smooth saturation, so the response to a count depends on where it is recorded. In the lag path, each band is transformed separately, and the even and odd components of its autocorrelation are retained, so the outer-band correlations reach the network at their own scale. The masks are centrosymmetric, so the odd component reflects the diffraction asymmetry associated with differential phase contrast (DPC)~\cite{Lazic2016}. The integrated detector signals condition the reconstruction features through feature-wise linear modulation (FiLM)~\cite{Perez2018}. All views come from one measured pattern without a probe estimate, and each band, gain, and lag view has a physical meaning whose parameters the data determine.

Controlled front-end comparisons and ablations link the gains to these two mismatches. With the backbone fixed to PtychoNN~\cite{Cherukara2020}, SPLICE gives higher per-patch amplitude and phase SSIM than both image-space HDR front ends at every tested dose, down to 2\% of full dose. In the full model, the complete representation outperforms every single-channel input on both datasets, and removing only the even or only the odd lag components lowers real-world phase SSIM by 3.13 or 1.64 points.

The main contributions of this paper are as follows:
\begin{itemize}
\item We identify a major limitation of direct ptychographic networks: they represent each diffraction pattern as an image at the input. As a result, one global intensity transform improves results on one dataset but degrades them on another, and neither image-space HDR front end improves both amplitude and phase SSIM over raw counts on real-world data.
\item To address this limitation, we introduce SPLICE, a front end that organizes a single diffraction pattern into learned scattering bands. An implicit neural network shapes the virtual detectors, and SPLICE uses the same bands to rescale intensities with band-specific gains and smooth saturation and to extract the even and odd components of the band-filtered exit-wave autocorrelations.
\item On simulated data, SPLICE-Ptycho improves per-patch amplitude and phase SSIM by 13.97\% and 18.44\%, respectively, over the strongest of four direct baselines for each output. On all three real-world X-ray scans, it outperforms all four baselines in every amplitude and phase metric, and the relative gain in stitched amplitude SSIM exceeds 10\% on two of them.
\end{itemize}

\section{Related Work}
\label{sec:related}

\subsection{Deep Learning-Based Ptychographic Reconstruction}
Iterative solvers use Fourier intensity and scan overlap to estimate the object and often the probe~\cite{Maiden2009,Thibault2008}. Automatic differentiation and learned update modules extend this approach~\cite{Kandel2019,DeepIterative2022}. Physics-based networks and neural fields can also be fitted to measured intensities through a forward model without paired labels~\cite{Hoidn2023,Manekar2024,Vong2025,Zhang2025INR,Li2026PtyINR,Wang2026STNF,Zhao2026ResNF}. Our setting is supervised reconstruction: as in direct ptychographic networks~\cite{Cherukara2018,Cherukara2020,Babu2023}, a trained network predicts an object patch from one pattern. PtychoFormer and PtychoDV use Transformers for feature extraction~\cite{Nakahata2024,Gan2024}. PPN encodes detector geometry through polar-coordinate attention~\cite{Yue2025}. SPLICE uses detector coordinates at the input: its masks weight the counts that enter each intensity view and its corresponding lag transform.

\subsection{Diffraction Representation and Dynamic-Range Handling}
Multi-exposure fusion~\cite{Kodgirwar2024} extends the acquired dynamic range. Saturated-pixel models account for clipping in the measurement process~\cite{Ruan2026}. For a pattern that has already been recorded, several direct reconstruction methods apply the same intensity mapping at every detector position. Reported choices include global normalization~\cite{Hoidn2023}, square-root scaling~\cite{Chang2023,Pan2023}, logarithmic compression~\cite{Yue2025}, and a power law with exponent 0.1~\cite{Friedrich2023}. Vong et al.~\cite{Vong2026} examine consistency under illumination-dependent changes in measurement scale. A further alternative is to learn an intensity mapping from image-space neighborhoods, as in TA-ISP~\cite{Chen2026TAISP} and Scene-TMO~\cite{Li2025SceneTMO}. We compare TA-ISP and Scene-TMO, as image-space HDR front ends, with SPLICE in Section~\ref{sec:res_hdr}.

Other diffraction representations use either regional counts or transforms of a pattern. Virtual detectors integrate intensities over disks or annuli~\cite{Ophus2019,Savitzky2021}, and DPC relates the diffraction center of mass to the exit-wave phase gradient~\cite{Lazic2016}. Patterson analysis uses the inverse Fourier transform of diffraction intensities to reveal interatomic pair vectors~\cite{Patterson1934}. The exit-wave power cepstrum transforms the logarithm of each pattern~\cite{Padgett2020}, while Wigner-distribution deconvolution uses the scan and probe to recover the object~\cite{Rodenburg1992}. Chiang et al.~\cite{Chiang2026} use pretrained autoencoders and latent-domain reconstruction for stitched interferometric measurements in optical diffraction tomography. Physics-based learned design optimizes microscope illumination for phase reconstruction~\cite{Kellman2019}. In contrast, SPLICE learns, after acquisition, a partition of reciprocal space that jointly defines the intensity and autocorrelation views of a single diffraction pattern. The encoder thus receives the correlations of each band alongside its intensity view.

\subsection{Circular Phase Representation in Neural Reconstruction}
Most direct supervised networks regress phase as a scalar with a pixel-wise Euclidean loss~\cite{Cherukara2018,Cherukara2020,Chang2023,Pan2023,Yue2025}. Because phase is defined modulo $2\pi$, such a target is discontinuous at the branch cut~\cite{BioucasDias2007,Yang2021}. Cosine--sine outputs remove this discontinuity by embedding the angle on the unit circle and have been used in learned 4D-STEM phase retrieval~\cite{Friedrich2021,Friedrich2023}, and sine and cosine shifting losses regularize single-pattern fringe phase retrieval~\cite{Song2023}; other methods reconstruct the real and imaginary parts of the object~\cite{Vong2025,Wang2026STNF} or use complex-valued networks~\cite{Zhao2026ResNF}. SPLICE-Ptycho uses a projected cosine--sine output, and we test how the choice of output coordinates affects reconstruction when a shift of the phase reference moves the labels across the branch cut while leaving the measured intensities unchanged (Section~\ref{sec:res_phase}).

\section{SPLICE-Ptycho}
\label{sec:method}

\subsection{Problem Formulation and Overview}
\label{sec:problem}
We consider a ptychographic experiment in which a coherent probe \(P(\mathbf r)\) illuminates a specimen with complex transmission function \(O(\mathbf r)=A(\mathbf r)\exp(i\phi(\mathbf r))\) at overlapping scan positions \(\{\mathbf r_j\}_{j=1}^{J}\). The detector records the far-field intensity of the exit wave \(\psi_j(\mathbf r)=P(\mathbf r-\mathbf r_j)O(\mathbf r)\),
\begin{equation}
\label{eq:diffraction}
I_j(\mathbf q)=\left|\mathcal F\{\psi_j\}(\mathbf q)\right|^2,
\end{equation}
where \(\mathcal F\) denotes the Fourier transform and \(\mathbf q\) the reciprocal-space coordinate; the phase of the Fourier field is not recorded.

\begin{figure*}[!t]
\centering
\includegraphics[width=\linewidth]{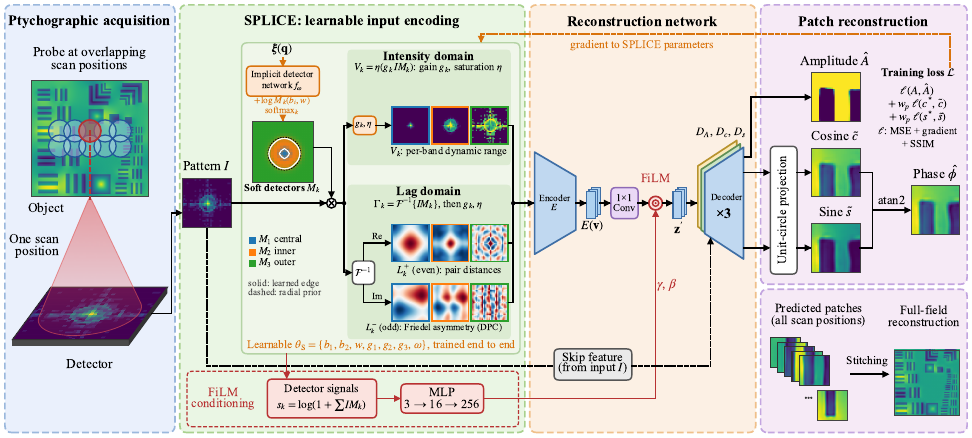}
\caption{Overview of SPLICE-Ptycho. A coherent probe scans the object at overlapping positions, and each position yields one far-field pattern \(I\) (probe footprints enlarged). SPLICE multiplies \(I\) by three learnable masks \(M_k\), the soft virtual detectors, given by an implicit detector network \(f_\omega\). Each band gives an intensity view \(V_k\) and, through \(\Gamma_k=\mathcal F^{-1}\{IM_k\}\), even and odd lag views \(L_k^{\pm}\) (compressed scales for display); its parameters (orange) are trained end to end with the network. The nine views are stacked as the input of one encoder \(E\), followed by a bias-free $1{\times}1$ convolution, and the integrated, log-transformed, and standardized detector signals set the FiLM parameters. Three decoders, with a skip feature from \(I\) at the second block, predict \(\hat A\) and \((\hat c,\hat s)\), which are normalized to \((\tilde c,\tilde s)\) to give \(\hat\phi=\operatorname{atan2}(\tilde s,\tilde c)\). The example pattern and patch outputs are from the simulated test set.}
\label{fig:architecture}
\end{figure*}

At each scan position the network predicts the amplitude and phase of the illuminated object patch. Its front end forms three weighted patterns \(I_j M_k\) from a learned partition of reciprocal space. Each weighted pattern is used twice: a band-specific intensity response sets the numerical scale of its counts, and an inverse Fourier transform exposes their contribution to the exit-wave autocorrelation. The nine views \(\mathbf v(I_j)=[V_k;L_k^{+};L_k^{-}]_{k=1}^{3}\) enter one encoder, and the integrated detector signals \(\mathbf s(I_j)\) condition its features through FiLM. A skip path receives the original intensity \(I_j\), so the network is \(f_\theta(\mathbf v(I_j),\mathbf s(I_j),I_j)\mapsto(\hat A_j,\hat\phi_j)\). Task-specific decoders predict the amplitude and a projected cosine--sine phase, and full-field images are formed by stitching the reconstructed patches (Fig.~\ref{fig:architecture}). Sections~\ref{sec:splice} and \ref{sec:film} describe SPLICE and the detector-signal conditioning, Section~\ref{sec:network} the reconstruction network, and Section~\ref{sec:optim} the training objective and procedure.

\begin{figure}[!t]
\centering
\includegraphics[width=0.93\linewidth]{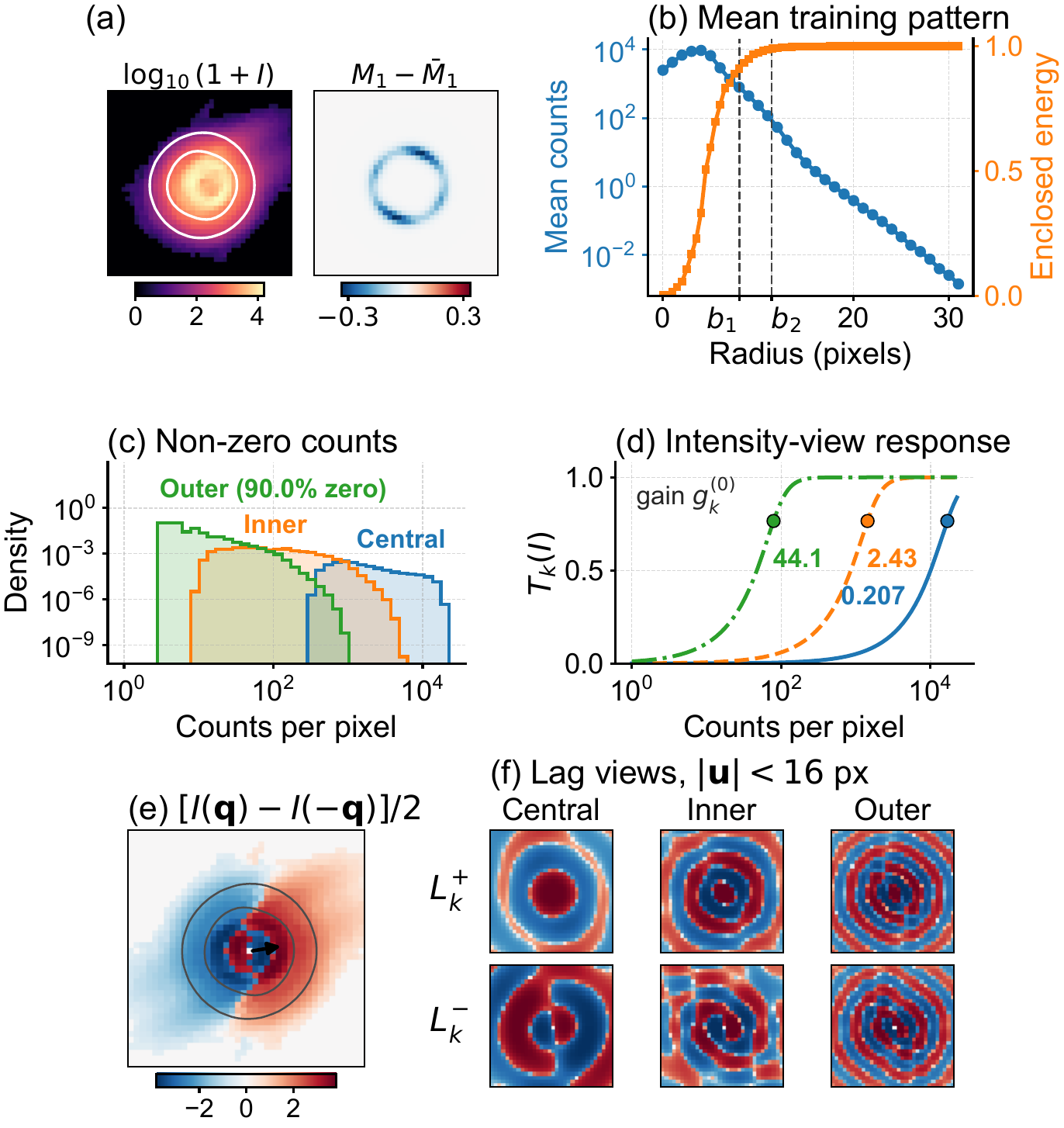}
\caption{Saturation-aware intensity and lag encoding of scan W. (a) Median-count pattern (central $40{\times}40$ pixels) with learned band edges (\(M_1, M_3=0.5\)), and the residual \(M_1-\bar M_1\) learned by \(f_\omega\) relative to the radial prior. (b) Radial counts and enclosed energy of the mean training pattern; dashed lines: \(b_1^{(0)}, b_2^{(0)}\). (c) Non-zero counts per band, labeled with the zero-count fraction. (d) Intensity-view responses \(\eta(g_k^{(0)}I/I_{\mathrm{sat}})\); markers: 99.5th percentile of each band. (e) Odd part \([I(\mathbf q)-I(-\mathbf q)]/2\) of (a); arrow: center-of-mass direction. (f) Lag views \(L_k^{\pm}\) of (a), \(|\mathbf u|<16\) pixels. Signed maps: \(\operatorname{sgn}(x)\log_{10}(1+|x|)\).}
\label{fig:splice_mechanism}
\end{figure}

\subsection{SPLICE: Saturation-Aware Partitioned Lag--Intensity Correlation Encoding}
\label{sec:splice}
\label{sec:dr}
SPLICE represents each scattering band of the pattern separately. Fig.~\ref{fig:splice_mechanism}(a)--(c) illustrates this on the real-world scan W (Section~\ref{sec:data}). The radially averaged intensity peaks at a radius of about 4 pixels and then falls smoothly, with no sharp disk edge. The radii enclosing 90\% and 99\% of the energy of the mean training pattern are 8 and 11.4 pixels. Across individual patterns, the first radius contains a median 91.3\% of the counts. The resulting bands have markedly different count distributions, and 90.0\% of the outer-band pixels record no count. A single mapping of the whole pattern places these distributions on one numerical scale. SPLICE therefore learns the band partition (Section~\ref{sec:dual_gain}), gives each band its own intensity response (Section~\ref{sec:views}), and computes a separate lag map for each band (Section~\ref{sec:lag}).

\subsubsection{Learnable Virtual-Detector Partitioning}
\label{sec:dual_gain}
The first stage of SPLICE splits \(I\) into three bands with soft virtual detectors. With \((r,\vartheta)\) the polar coordinates of \(\mathbf q\) about the pattern center, sigmoid edges \(\sigma_i=\sigma((r-b_i)/w)\) give radial masks \(\bar M_1=1-\sigma_1\), \(\bar M_2=\sigma_1(1-\sigma_2)\), and \(\bar M_3=\sigma_2\), which an implicit detector network \(f_\omega\) reshapes:
\begin{equation}
\label{eq:masks}
M_k(\mathbf q)=\operatorname{softmax}_k\big(\log\bar M_k(r)+\alpha f_\omega(\boldsymbol\xi(\mathbf q))_k\big),
\end{equation}
where \(\boldsymbol\xi=(r/r_{\max},\cos2\vartheta,\sin2\vartheta,\cos4\vartheta,\sin4\vartheta)\), \(r_{\max}\) is the largest detector radius, and \(\alpha=8\) sets the scale of \(f_\omega\) relative to \(\log\bar M_k\). The 5--32--32--3 \(\tanh\) perceptron \(f_\omega\) takes normalized radius and angular harmonics as inputs, allowing the band edges to follow the anisotropy of the patterns (Fig.~\ref{fig:splice_mechanism}(a)). The softmax keeps \(\sum_kM_k=1\), and the even angular harmonics give \(\boldsymbol\xi(\mathbf q)=\boldsymbol\xi(-\mathbf q)\), so each mask is centrosymmetric and the odd lag views (Section~\ref{sec:lag}) carry only the Friedel asymmetry of \(I\). Conventional 4D-STEM virtual detectors are disks and annuli~\cite{Ophus2019} whose collection angles are tuned to each specimen~\cite{Gnanasekaran2018}; SPLICE learns both their edges and their shape end to end with the reconstruction network and uses the same masks for the intensity and lag views.

\subsubsection{Learnable Saturation-Aware Intensity Views}
\label{sec:views}
The second stage gives each band its own intensity response, a learnable gain \(g_k\) followed by a common smooth knee \(\eta\) (Fig.~\ref{fig:splice_mechanism}(d)), which forms a two-dimensional view:
\begin{equation}
\label{eq:views}
\eta(u)=\frac{u}{(1+u^4)^{1/4}},\qquad
V_k=I_{\mathrm{sat}}\,\eta\!\left(\frac{g_kIM_k}{I_{\mathrm{sat}}}\right),
\end{equation}
where the constant \(I_{\mathrm{sat}}\) sets the units of the views. The knee \(\eta\) is nearly linear for small \(u\) and approaches one smoothly, more sharply with the fourth power than with a square, so bright pixels are compressed rather than clipped. At the initial gains, 3--4\% of the nonzero outer-band pixels, carrying 22--27\% of its energy, lie above the knee. Through \(g_k\), each band learns its own knee position \(I_{\mathrm{sat}}/g_k\).

\subsubsection{Band-Resolved Even and Odd Lag Views}
\label{sec:lag}
The lag path transforms the counts in each band separately. On the training patterns, the outer band contributes at most 0.006\% of the even and 0.05\% of the odd energy in the full-pattern lag map. Computing a separate map for each band makes these weak outer-band contributions available at their own scale. For each mask, the inverse Fourier transform over detector coordinates gives
\begin{equation}
\label{eq:gamma}
\Gamma_k(\mathbf u)=\mathcal F^{-1}\{I M_k\}(\mathbf u),
\end{equation}
where \(\mathbf u\) denotes the lag. By the Wiener--Khinchin theorem, \(\mathcal F^{-1}\{I\}\) is the autocorrelation of the exit wave \(\psi\), so \(\Gamma_k\) is a band-filtered map of pair distances in \(\psi\), obtained directly from the measurement. Because the masks sum to one, \(\sum_k\Gamma_k=\mathcal F^{-1}\{I\}\); SPLICE keeps these band components apart and scales each separately. Because \(M_k\) is learned, the band resolved by each lag view moves with the learned boundaries. Since \(IM_k\) is real, \(\Gamma_k\) is Hermitian: \(\operatorname{Re}(\Gamma_k)\) is the transform of the even part of \(IM_k\), and \(\operatorname{Im}(\Gamma_k)\) is the transform of its odd part, \((I(\mathbf q)-I(-\mathbf q))M_k(\mathbf q)/2\), which is the Friedel asymmetry.

\begin{property}
\label{prop:dpc}
For an \(N{\times}N\) pattern with \(\mathbf q\) measured from its center and \(\mathcal F^{-1}\) normalized by \(1/N^2\),
\begin{equation}
\label{eq:dpc}
\nabla_{\mathbf u}\operatorname{Im}\big(\Gamma_k(\mathbf u)\big)\big|_{\mathbf u=\mathbf 0}=\frac{2\pi}{N^3}\sum_{\mathbf q}\mathbf q\,I(\mathbf q)M_k(\mathbf q).
\end{equation}
With \(M_k\equiv1\), this is \(2\pi/N^3\) times the total count times the center of mass of \(I\), the signal of DPC~\cite{Lazic2016}.
\end{property}

Differentiating \(\operatorname{Im}(\Gamma_k(\mathbf u))=N^{-2}\sum_{\mathbf q}I(\mathbf q)M_k(\mathbf q)\sin(2\pi\mathbf q\cdot\mathbf u/N)\) at \(\mathbf u=\mathbf 0\) gives (\ref{eq:dpc}). The odd component vanishes at the origin, and dividing (\ref{eq:dpc}) by the band's total count gives its center of mass up to the factor \(2\pi/N^3\). Each odd lag view therefore extends the DPC signal from one center-of-mass vector per pattern to a band-resolved map over all lags. As for DPC, this signal reflects the exit-wave phase, which includes the probe~\cite{Lazic2016}; the network can learn its relation to the object phase from the training labels. Fig.~\ref{fig:splice_mechanism}(e) shows the measured asymmetry and center-of-mass direction, and Fig.~\ref{fig:splice_mechanism}(f) shows the corresponding band-resolved lag views. For input to the encoder, both components share the band's gain and undergo sign-preserving compression:
\begin{equation}
\label{eq:lagviews}
L_k^{\pm}=\rho\,I_{\mathrm{sat}}\operatorname{sgn}(a_k^{\pm})\,\eta(|a_k^{\pm}|),\quad
a_k^{\pm}=\frac{g_k\,\Gamma_k^{\pm}}{g_k^{(0)}\kappa_k^{\pm}},
\end{equation}
where \(\Gamma_k^{+}=\operatorname{Re}(\Gamma_k)\), \(\Gamma_k^{-}=\operatorname{Im}(\Gamma_k)\), \(\kappa_k^{\pm}\) is the 99.5th percentile of \(|\Gamma_k^{\pm}|\) over the training patterns, and \(\rho=0.85\) sets their range; their knees move with the learned \(g_k\) (Section~\ref{sec:splice_init}).

\subsubsection{Parameters and Initialization}
\label{sec:splice_init}
\input{tables/table_splice_params.tex}
SPLICE is the first layer of the network and outputs nine channels, one intensity view and two lag views per band. Its learnable parameters are six scalars and the 1,347 parameters of the implicit detector network, \(\theta_{\mathrm S}=\{b_1,b_2,w,g_1,g_2,g_3,\omega\}\) (Table~\ref{tab:splice_params}), trained end to end with the network weights on the same loss \(\mathcal L\) and selected at the same validation epoch. We initialize the band boundaries and gains from the training diffraction patterns alone, without object labels or a probe estimate. Here \(\bar I\) is the mean training pattern, and \(Q_{99.5}\) is the 99.5th percentile of the training pixels with \(M_k>0.5\), which the headroom \(\rho\) compresses by less than 10\%, since \(\eta(\rho)/\rho=0.90\). The learned boundaries remain ordered in every trained model. The learned bands also have a direct physical interpretation: the learned \(b_1\) and \(b_2\) lie within 0.6 pixels of the radii enclosing 90\% and 99\% of the energy of the probe far field \(|\mathcal F\{P\}|^2\) on all four datasets of Section~\ref{sec:data} (the simulation probe, the released probes of IC2 and TP2, and a probe fitted to the training data of W). The central band therefore corresponds to the bright-field disk of the probe, and the outer bands collect the dark-field scattering of the specimen. On IC2 and TP2, whose zone-plate probe gives an annular bright field, \(b_1\) lies within 0.8 pixels of its outer edge. The last layer of \(f_\omega\) and the encoder weights that read the lag channels are initialized to zero, so training starts from the radial masks and the intensity views alone.

\subsection{Detector-Signal Conditioning}
\label{sec:film}
The intensity views compress the counts within each band. To retain a measure of how much signal each detector collected before compression, we condition the encoder features \(\mathbf z\) (Section~\ref{sec:network}) on the band totals through FiLM. The three detector signals are
\begin{equation}
\label{eq:readout}
s_k=\log\Bigl(1+\sum_{\mathbf q}I(\mathbf q)M_k(\mathbf q)\Bigr),\quad k=1,2,3,
\end{equation}
standardized with training means and standard deviations and clipped to \([-5,5]\). A perceptron with one hidden layer of 16 rectified linear units (ReLUs) predicts channel-wise \(\gamma,\beta\in\mathbb R^{C}\), which modulate the feature as \(\mathbf z'=\mathbf z\odot(1+\gamma)+\beta\). Its last layer is zero-initialized, so training starts from the unconditioned model; with \(C=128\), the perceptron has 4,416 parameters. All decoders share \(\mathbf z'\), so the measured detector signals condition the representation from which both amplitude and phase are reconstructed, while each task keeps its own decoder.

\subsection{Reconstruction Network}
\label{sec:network}
SPLICE-Ptycho uses one encoder \(E\), whose nine input channels are the stacked views \(\mathbf v\), so that the first convolution can combine bands and domains directly. The encoder contains three convolutional stages with channel widths (57, 114, 128), $5{\times}5$ kernels, stride-2 downsampling, and ReLU activations, mapping \(\mathbb R^{9\times N\times N}\) to \(\mathbb R^{128\times N/8\times N/8}\). A bias-free $1{\times}1$ convolution \(\mathbf K\) projects its output to \(\mathbf z=\mathbf K E(\mathbf v)\), which FiLM modulates to \(\mathbf z'\) (Section~\ref{sec:film}). A learnable skip path, two stride-2 $3{\times}3$ convolutions with an intermediate ReLU, extracts a feature map \(\mathbf h\in\mathbb R^{64\times N/4\times N/4}\) from the original intensity \(I\). Three decoders of identical structure reconstruct the amplitude \(\hat A\) and the phase coordinates \(\hat c\) and \(\hat s\) from \(\mathbf z'\). Each applies three blocks of two $3{\times}3$ convolutions with ReLU activations and $2{\times}$ bilinear upsampling, receives \(\mathbf h\) at the second block (128 + 64 input channels), and ends in a $3{\times}3$ output convolution. Because amplitude is bounded and nonperiodic, the amplitude decoder ends in a sigmoid. The \(\hat c\) and \(\hat s\) outputs are linear and are coupled by the projection below, as coordinates of one periodic quantity rather than separate tasks. SPLICE-Ptycho has 2,132,898 parameters.

\label{sec:phase}Phase is predicted as its cosine and sine coordinates, which are projected pixel-wise onto the unit circle and converted to an angle,
\begin{equation}
\label{eq:unit_norm}
(\tilde c,\tilde s)=\frac{(\hat c,\hat s)}{\sqrt{\hat c^2+\hat s^2+\varepsilon}},\quad
\hat\phi=\operatorname{atan2}(\tilde s,\tilde c),
\end{equation}
with \(\varepsilon=10^{-8}\), which avoids division by zero and leaves the projected coordinates at unit length except near the origin. The projected coordinates are trained against the targets \((\cos\phi,\sin\phi)\). Unlike a scalar phase target, this representation is continuous across the \(\pm\pi\) branch cut: phases on opposite sides of the cut are neighboring points in the output plane. Because the projection already bounds the output, the raw coordinates need no output activation. Section~\ref{sec:res_phase} compares the cosine--sine output with scalar phase prediction under matched conditions.

\subsection{End-to-End Optimization}
\label{sec:optim}
Training minimizes one objective \(\mathcal L\) over the network weights \(\theta\) and the SPLICE parameters \(\theta_{\mathrm S}\). It is built from a per-image loss \(\ell_\lambda\), which compares a target \(X\) with a prediction \(\hat X\) through mean squared error (MSE), gradient, and SSIM terms; \(\mathcal L\) applies \(\ell_\lambda\) to the amplitude and to each projected phase coordinate:
\begin{equation}
\label{eq:loss}
\begin{aligned}
\ell_{\lambda}(X,\hat X)&=\mathcal L_{\mathrm{MSE}}+\lambda_g\mathcal L_{\nabla}+\lambda\,(1-\mathrm{SSIM}),\\
\mathcal L&=\ell_{\lambda_s}(A,\hat A)+w_p\!\sum_{u\in\{c,s\}}\!\ell_{\lambda_s/2}(u^\ast,\tilde u),
\end{aligned}
\end{equation}
where \(\mathcal L_{\nabla}\) is the mean absolute error of the horizontal and vertical finite-difference gradients, \(c^\ast=\cos\phi\), \(s^\ast=\sin\phi\), \(w_p=1.3\), \(\lambda_g=0.12\), and \(\lambda_s=0.1\). Each phase coordinate takes half the SSIM weight, so the two coordinates together carry the SSIM weight of the amplitude before the factor \(w_p\). For unit-length coordinates, the phase-coordinate MSE equals \(2[1-\cos(\hat\phi-\phi)]\), so the objective penalizes the circular phase error directly, without a separate circular or unit-norm term.

During training of the full SPLICE-Ptycho model, we draw a dose fraction \(p\sim\mathcal U(p_{\min},1)\), with \(p_{\min}=0.1\). We approximate binomial thinning by drawing from \(\mathcal N\big(pI,\,p(1-p)I\big)\), rounding to nonnegative integers, and dividing by \(p\). This approximately preserves the expected intensity while increasing the counting noise. The views, detector signals, and skip path all receive the same thinned pattern. At inference they receive the measured pattern.

Algorithm~\ref{alg:pipeline} summarizes data-driven initialization, training, and inference. On the real-world data, the initial statistics use every seventh training pattern, and each scan is initialized independently with the same procedure.

\begin{algorithm}[!t]
\caption{SPLICE data-driven initialization, training, and inference}
\label{alg:pipeline}
\begin{algorithmic}[1]
\small
\Require training set $\mathcal D_{\mathrm{train}}=\{(I_n,A_n,\phi_n)\}_{n=1}^{N_{\mathrm{train}}}$; $I_{\mathrm{sat}}$; epochs $N_{\mathrm{ep}}$; minimum dose $p_{\min}$
\Ensure network weights $\theta$, SPLICE parameters $\theta_{\mathrm S}$ through offsets $\boldsymbol\delta=(\delta_{b_i},\delta_w,\delta_{g_k})$ and $\omega$; reconstruction $(\hat A,\hat\phi)$ of an unseen pattern $I^\ast$
\Function{Splice}{$I;\theta_{\mathrm S}$} \Comment{learnable; one pattern, no probe}
\State $M_k\gets$ Eq.~(\ref{eq:masks}) with $b_i$, $w$, $f_\omega$ \Comment{learned detectors}
\State $V_k\gets I_{\mathrm{sat}}\,\eta(g_kIM_k/I_{\mathrm{sat}})$ \Comment{intensity domain}
\State $\Gamma_k\gets\mathcal F^{-1}\{IM_k\}$ \Comment{lag domain, probe-free}
\State $L_k^{+},L_k^{-}\gets$ Eq.~(\ref{eq:lagviews}) on $\operatorname{Re}(\Gamma_k)$, $\operatorname{Im}(\Gamma_k)$ \Comment{odd: Friedel}
\State $s_k\gets\log\bigl(1+\sum_{\mathbf q}IM_k\bigr)$ \Comment{detector signals}
\State \Return $\mathbf v=[V_k;L_k^{+};L_k^{-}]_{k=1}^{3}$, $\mathbf s$
\EndFunction
\Statex \textbf{Stage 1: data-driven initialization from training patterns}
\State $b_1^{(0)},b_2^{(0)}\gets$ radii enclosing 90\% and 99\% of the energy of $\bar I$
\State $g_k^{(0)}\gets\rho\,I_{\mathrm{sat}}/Q_{99.5}(IM_k)$; \ $\kappa_k^{\pm}\gets Q_{99.5}(|\Gamma_k^{\pm}|)$
\State $\boldsymbol\mu_{\mathbf s},\boldsymbol\sigma_{\mathbf s}\gets$ mean and standard deviation of $\mathbf s$; \ $\theta$ random; $\boldsymbol\delta$, last layer of $f_\omega\gets\mathbf 0$
\Statex \textbf{Stage 2: training}
\For{epoch $=1,\dots,N_{\mathrm{ep}}$}
\For{each mini-batch $(I,A,\phi)$ of $\mathcal D_{\mathrm{train}}$}
\State $I\gets\big\lfloor\mathcal N\big(pI,\,p(1-p)I\big)\big\rceil_{+}/p$, \ $p\sim\mathcal U(p_{\min},1)$ \Comment{dose thinning}
\State $(\hat A,\tilde c,\tilde s)\gets f_\theta(\textsc{Splice}(I;\theta_{\mathrm S}),I)$ \Comment{Eq.~(\ref{eq:unit_norm})}
\State update $\theta$, $\boldsymbol\delta$, and $\omega$ jointly on $\mathcal L$ \Comment{Eq.~(\ref{eq:loss})}
\EndFor
\State evaluate $\mathcal L$ on the validation set
\EndFor
\State keep $(\theta,\theta_{\mathrm S})$ of the epoch with the lowest validation loss
\Statex \textbf{Stage 3: inference}
\State $(\hat A,\tilde c,\tilde s)\gets f_\theta(\textsc{Splice}(I^\ast;\theta_{\mathrm S}),I^\ast)$; \ $\hat\phi\gets\operatorname{atan2}(\tilde s,\tilde c)$
\State \Return $(\hat A,\hat\phi)$; full-field images are obtained by stitching
\end{algorithmic}
\end{algorithm}

\section{Experiments}
\label{sec:results}

\subsection{Experimental Setup}
\label{sec:setup}\label{sec:data}\label{sec:training}\label{sec:metrics}
\textit{Datasets.}
Each dataset is evaluated on a held-out spatial block. Training and validation exclude positions whose object patches overlap the test region.

The simulated data are generated from the modified 1951 USAF resolution chart of AD\_LTEM~\cite{Zhou2021}, with amplitude in $[0.5,1]$ and a phase range of 0.8\,rad. A $32{\times}32$ probe with 75\% overlap is scanned over a $61{\times}61$ grid (3{,}721 patterns), and Poisson and Gaussian noise are added following~Yue et al.~\cite{Yue2025}. The real-world data are a measured X-ray ptychography scan of~Cherukara et al.~\cite{Cherukara2020}, acquired at sector 26 of the Advanced Photon Source from a tungsten test pattern with randomly etched features. It covers a $161{\times}161$ grid (25{,}921 patterns, 30\,nm step), recorded with a Medipix3 detector and resized to $64{\times}64$, with labels from an iterative reconstruction. We refer to this scan as W, as in~\cite{Vong2025}. Two further real-world scans, IC2 (a large circuit board) and TP2 (a test pattern with alignment markers), come from the public release of Vong et al.~\cite{Vong2025}, acquired with the Velociprobe at the Advanced Photon Source (9{,}436 and 7{,}709 patterns of $64{\times}64$ pixels, labeled by least-squares maximum-likelihood reconstruction). 

The test sets of the simulated data and W are the lower-right $12{\times}12$ block (144 patterns) and the $60{\times}60$ block of the last 60 rows and first 60 columns (3{,}600 patterns). Training and validation use only positions outside the test region and a buffer ring of three (simulated) or 21 (W) positions, so that no training patch shares object pixels with the test region. This leaves 3{,}496 and 19{,}360 patterns, of which 100 and 805 are held out for validation. For IC2 and TP2, the test sets are corner blocks spanning 39\% of the scan range in each direction (1{,}448 and 1{,}205 patterns); positions whose object patch overlaps a test patch are discarded, and 276 and 240 of the remaining 6{,}645 and 5{,}772 are held out for validation. The front-end comparison (Section~\ref{sec:res_hdr}) and the ablation (Section~\ref{sec:res_ablation}) also use a sparse real-world setting of W that keeps every second scan row and column of the pool (4{,}677 training and 203 validation patterns).

For the branch-cut study (Section~\ref{sec:res_phase}), the noisy patterns are unchanged and the constant \(\pi-\operatorname{median}(\phi_{\mathrm{train}})=4.43\)\,rad is added to the simulated phase labels before wrapping them to \((-\pi,\pi]\). This offset leaves \eqref{eq:diffraction} and hence the inverse problem unchanged, and 76\% of the training patches and all test patches then cross the branch cut. Metrics are evaluated on the continuous phase.

\textit{Training.}
Amplitude labels are min--max normalized to $[0,1]$, using the full dataset range for simulated data and the range of the training and validation pool for real-world data. SPLICE uses \(I_{\mathrm{sat}}=4095\) in all experiments. The SSIM term of the loss uses an $11{\times}11$ Gaussian window with \(\sigma=1.5\), \(C_1=0.01^2\), and \(C_2=0.03^2\). SPLICE-Ptycho is trained with Adam~\cite{kingma2015adam}, batch size 64, and gradient-norm clipping at 1 for 45 epochs, with a triangular-2 cyclic learning rate between \(10^{-4}\) and \(10^{-3}\) and a half-cycle of six epochs~\cite{Smith2017}; the epoch with the lowest validation loss is retained. Values are averaged over five training runs, or three for the branch-cut study; differences are paired by seed.

\textit{Evaluation.}
Amplitude and phase are evaluated by MSE, mean absolute error (MAE), peak signal-to-noise ratio (PSNR), and SSIM, per test patch and on the stitched test region. For scoring, labels and predictions are min--max normalized with the dataset range; patch SSIM uses the test-label range as its data range, and stitched SSIM uses the range of the stitched label. Simulated patches are stitched by feathered averaging~\cite{Szeliski2006}, with a weight that decays quadratically from the patch center to suppress seam artifacts; real-world patches contribute a central square of about six median scan steps (18, 16, and 38 pixels wide for W, IC2, and TP2) for all methods. Gains over the compared methods are reported as relative SSIM improvements, and other SSIM differences in percentage points, written as points.

\subsection{Performance Comparison on the Simulated Dataset}
\label{sec:benchmark}\label{sec:baselines}
\begin{figure*}[!t]
\centering
\includegraphics[width=0.9\linewidth]{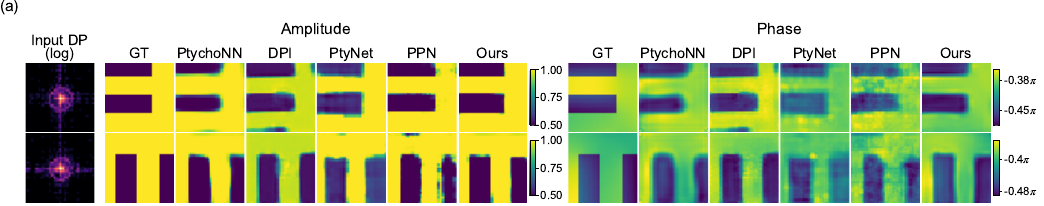}\\[3pt]
\includegraphics[width=0.9\linewidth]{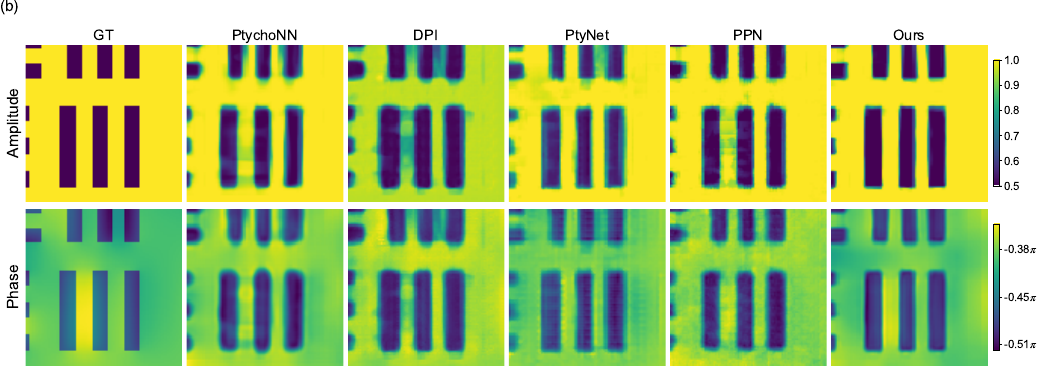}
\caption{Reconstructions of the simulated test data by PtychoNN, DPI, PtyNet, PPN, and SPLICE-Ptycho, from one of the five runs in Table~\ref{tab:benchmark}. (a) Two test patterns (rows): input diffraction pattern, then amplitude and phase; each color bar shows the ground-truth range of its panel. (b) Amplitude (top) and phase (bottom) stitched over the test region ($12{\times}12$ patterns).}
\label{fig:single}
\end{figure*}

\input{tables/table_benchmark.tex}

We compare SPLICE-Ptycho with four published reconstruction pipelines: PtychoNN~\cite{Cherukara2020}, DPI~\cite{Chang2023}, PtyNet~\cite{Pan2023}, and PPN~\cite{Yue2025}. Each baseline follows the preprocessing of its released implementation: raw counts for PtychoNN, min--max normalization for DPI and PPN, and square-root scaling followed by per-pattern maximum normalization for PtyNet. For DPI, which was designed for phase reconstruction, we use a two-channel final residual block to predict amplitude and phase. The other layers and training configuration follow the released implementation.

SPLICE-Ptycho gives the best mean in all 16 entries of Table~\ref{tab:benchmark}. On individual patches, it improves amplitude SSIM by 13.97\% over PPN and phase SSIM by 18.44\% over PtychoNN, the strongest baselines for the respective outputs. In the stitched reconstruction (Fig.~\ref{fig:single}(b)), it preserves the straight bar edges and corners in amplitude, and the bright band between the two left bars remains distinguishable in phase.

\subsection{Performance Comparison on Real-World X-Ray Datasets}
\label{sec:real}
\input{tables/table_real_merged.tex}

Table~\ref{tab:real} reports results for three real-world X-ray scans with $64{\times}64$ diffraction patterns, each trained and tested separately. Across the three scans, SPLICE-Ptycho has the best mean in each of the 24 entries. On W, it improves per-patch amplitude and phase SSIM by 6.77\% and 5.83\%, respectively, over the strongest baseline for each output.

\begin{figure*}[!t]
\centering
\includegraphics[width=0.9\linewidth]{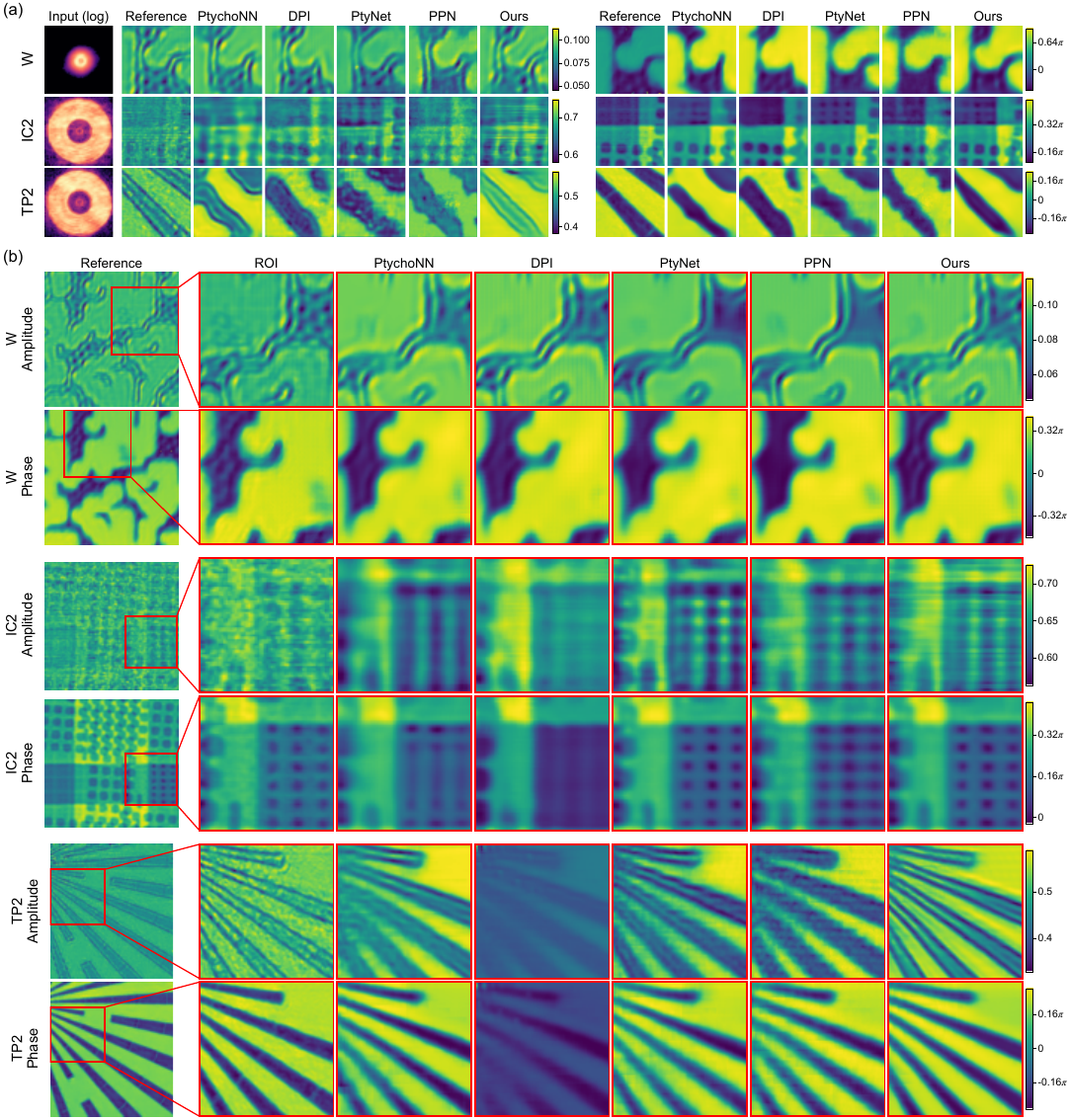}
\caption{Reconstructions of the real-world X-ray data (W, IC2, and TP2); within each dataset all methods use the same training seed. (a) One test sample per dataset: diffraction intensity (logarithmic scale), iterative reference, PtychoNN, DPI, PtyNet, PPN, and SPLICE-Ptycho; amplitude on the left, phase on the right. (b) Stitched reference with a region of interest (red box) and its zoom for every method, amplitude and phase rows per dataset; the W panels are shown before resampling to the $60{\times}60$ grid of the metrics.}
\label{fig:real}
\end{figure*}

On W (Fig.~\ref{fig:real}(a)), SPLICE-Ptycho preserves the thin paired edge lines of the etched features at their positions and widths, which DPI weakens and PtyNet smooths into broad bands. In the zoomed region (Fig.~\ref{fig:real}(b)), it reproduces the textured dark patch and the irregular boundary of the dark phase domain.

On IC2 and TP2 the largest relative gains occur after stitching the amplitude patches. Stitched amplitude SSIM reaches 46.26\% on IC2 and 73.86\% on TP2, improvements of 13.91\% and 10.24\% over the respective strongest baselines. In Fig.~\ref{fig:real}(b), the boundaries of the IC2 pads and the TP2 spokes are more distinct than in the DPI reconstructions.

\subsection{Comparison With Image-Space Front Ends}
\label{sec:res_hdr}
\begin{figure*}[!t]
\centering
\includegraphics[width=0.95\linewidth]{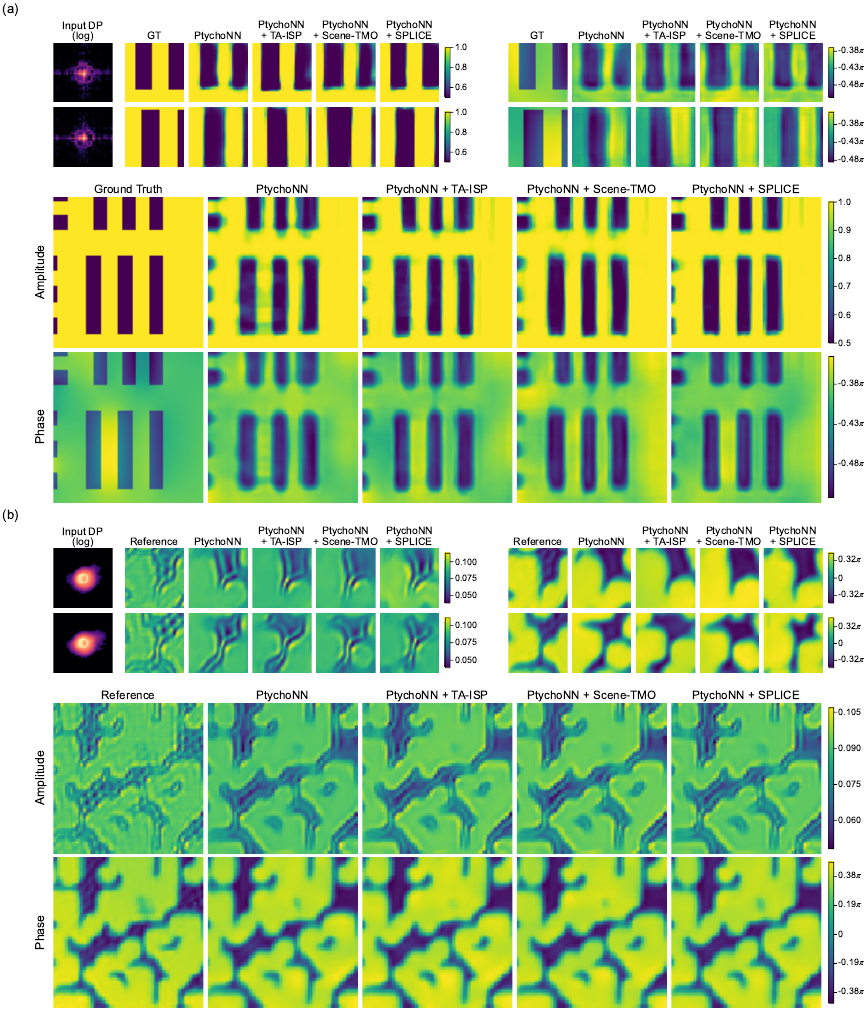}
\caption{Test reconstructions of the front ends on the fixed PtychoNN backbone, all from one training seed of Table~\ref{tab:hdr}. (a) Simulated data. (b) Real-world scan W with sparse training sampling (4,677 training and 203 validation patterns), scored on the full 3,600-pattern test region. The two patches above the stitched images are example patch reconstructions. Each color bar shows the range of the first column.}
\label{fig:hdr_recon}
\end{figure*}

\input{tables/table_hdr.tex}
\begin{figure}[!t]
\centering
\includegraphics[width=\columnwidth]{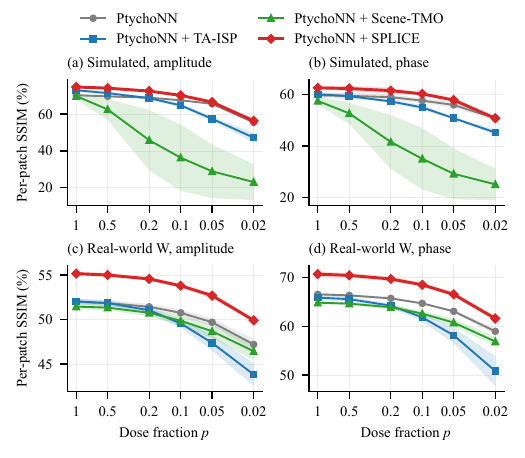}
\caption{Per-patch SSIM of the front ends of Table~\ref{tab:hdr} on test patterns binomially thinned to dose fraction $p$ and rescaled by $1/p$; no model is retrained. Lines show the mean over five seeds and shading the sample standard deviation. All front ends were trained on full-dose patterns. Dose thinning was applied only at test time.}
\label{fig:dose}
\end{figure}

RAW images span several orders of magnitude in intensity, as diffraction patterns do, and learnable HDR front ends from RAW image processing are the closest image-based alternative to SPLICE. They treat the pattern as an image and act on local neighborhoods across the whole frame. We test whether they can replace SPLICE. We compare the front ends on a common PtychoNN backbone using its official training configuration, including linear output heads and L1 losses. Each front end replaces the first convolution. SPLICE also conditions the bottleneck features on the integrated detector signals through FiLM. TA-ISP~\cite{Chen2026TAISP} and Scene-TMO~\cite{Li2025SceneTMO} apply their operators, adapted to one input channel, to \(I/I_{\max}\) and concatenate the output with a calibrated low-gain view. Raw-count PtychoNN is the control. All models in this comparison are trained on full-dose patterns.

On both datasets, SPLICE gives the highest mean SSIM and PSNR in every entry of Table~\ref{tab:hdr}. On simulated patches, TA-ISP improves amplitude SSIM over the raw-count control, and SPLICE improves it further. On W, both image-space front ends stay close to or below the raw-count control for per-patch SSIM, while SPLICE improves amplitude and phase SSIM over that control by 4.04\% and 4.76\%. The two kinds of front end differ in where the gain acts. The image-space operators process local neighborhoods across the whole frame, whereas SPLICE gives each scattering band its own gain, initially about 3{,}100 times higher in the outer than in the central band on simulated data and 213 times on W, and adds the correlations of each band through its lag views.

In Fig.~\ref{fig:hdr_recon}(a), raw-count PtychoNN shows faint ghost lines across the bars in both amplitude and phase, TA-ISP retains some of them in phase, and Scene-TMO widens the bars. With SPLICE, the same backbone produces uniformly dark bars with straight edges and a clean background. In the real-world patches (Fig.~\ref{fig:hdr_recon}(b)), SPLICE preserves the thin paired edge lines of the etched features, while Scene-TMO adds a ring artifact to the first patch.

\input{tables/table_ablation.tex}
Radiation-sensitive specimens are often measured at lower doses than the training scans. We therefore evaluate the front ends of Table~\ref{tab:hdr} on test patterns binomially thinned to a dose fraction $p$ and divided by $p$, without retraining. The test patterns are rounded to integer counts and thinned exactly; binomial thinning of Poisson counts yields Poisson counts at the lower dose, and all methods receive the same thinned patterns. As shown in Fig.~\ref{fig:dose}, SPLICE gives the highest per-patch amplitude and phase SSIM at every test dose on both datasets, down to $p=0.02$. At $p=0.02$ on the real-world data, it exceeds the strongest other front end by 2.71 and 2.65 points in amplitude and phase SSIM. The image-space front ends degrade faster than raw-count PtychoNN: from $p=1$ to $p=0.02$, TA-ISP loses 15.10 points of real-world phase SSIM, and Scene-TMO loses 46.63 points of simulated amplitude SSIM.

\subsection{Ablation Study of SPLICE-Ptycho}
\label{sec:res_ablation}\label{sec:res_phase}
\begin{table}[!t]
\centering
\caption{Phase Output Across the $\pm\pi$ Branch Cut (Simulated Data, SSIM in \%, Mean $\pm$ Sample Standard Deviation Over Three Seeds). A constant phase shift makes 76\% of training patches and all test patches cross $\pm\pi$; predictions are shifted back before scoring. C/S: cosine--sine output; St.: stitched test region; Patch: per patch. All rows use SPLICE-Ptycho and the same family of losses.}
\label{tab:phase}
\scriptsize
\setlength{\tabcolsep}{1pt}
\begin{tabular*}{\columnwidth}{@{\extracolsep{\fill}}lcccc@{}}\toprule
Phase output & St.\ amp. & St.\ phase & Patch amp. & Patch phase \\ \midrule
\textbf{C/S, projected} & \textbf{81.78$\pm$0.23} & \textbf{77.03$\pm$2.43} & \textbf{80.82$\pm$0.31} & \textbf{69.92$\pm$2.70} \\
C/S, unprojected & 81.43$\pm$0.39 & 76.43$\pm$1.06 & 80.51$\pm$1.02 & 67.95$\pm$0.82 \\
Scalar, circular loss & 77.28$\pm$0.92 & 51.04$\pm$1.68 & 75.41$\pm$0.96 & 37.18$\pm$3.61 \\
Scalar, $\pi\tanh$ & 73.40$\pm$1.50 & 4.61$\pm$1.51 & 71.98$\pm$1.22 & 4.90$\pm$1.41 \\
Scalar, min--max target & 79.82$\pm$0.15 & 10.22$\pm$3.87 & 78.80$\pm$0.15 & 13.93$\pm$0.72 \\
\bottomrule
\end{tabular*}
\end{table}

\begin{figure}[!t]
\centering
\includegraphics[width=\linewidth]{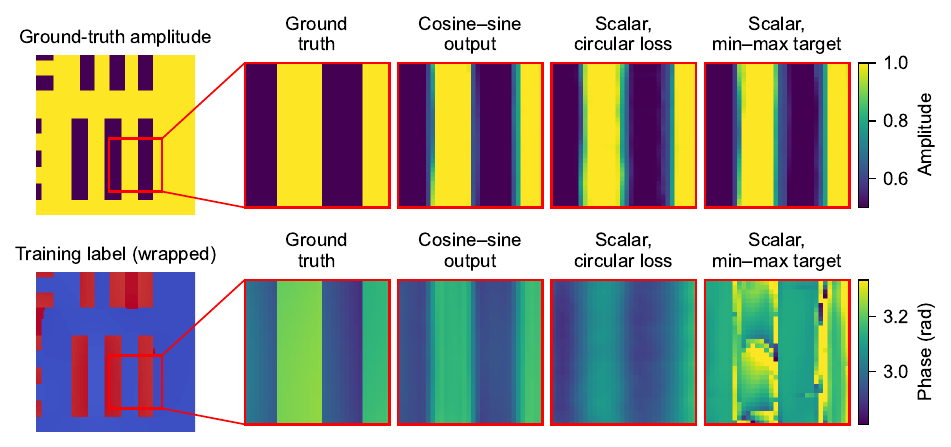}
\caption{Labels crossing the $\pm\pi$ branch cut. Left: ground-truth amplitude and shifted, wrapped phase label of the test region, with the zoomed patch marked. Right: ground truth, the projected cosine--sine output, and two scalar phase outputs from Table~\ref{tab:phase}, trained on the same patterns with the same seed. Phase includes the constant shift, so the ground truth crosses $\pi$.}
\label{fig:branchcut}
\end{figure}

Panel~A of Table~\ref{tab:ablation} first replaces SPLICE with a single-channel input: the measured counts on a linear scale or after a logarithmic, square-root, or power-law transform (\(I^{0.1}\)~\cite{Friedrich2023}), each scaled to \([0,I_{\mathrm{sat}}]\) by the maximum training count and trained without FiLM or dose thinning. The same transform can improve results on one dataset and degrade them on the other. The logarithm raises per-patch phase SSIM over the linear input by 2.38 points on simulated data, but lowers it by 16.16 points on W with sparse training sampling, where all three nonlinear transforms fall below the linear input for both outputs. The full model outperforms all four single-channel inputs for both outputs on both datasets.

Within the full model, the configuration with all three view types gives the highest mean for both outputs on both datasets. On W, phase SSIM is highest with both lag components: removing both lowers it by 0.68 points, a smaller drop than removing only the odd (1.64 points) or only the even components (3.13 points). The two components are therefore most effective together.

Removing the intensity views has its largest effect on simulated amplitude (2.61 points), and removing FiLM lowers all four means by 0.13--0.74 points. In Panels~B and C, the shared decoder lowers real-world amplitude SSIM by 2.00 points, the MSE-only loss lowers simulated phase SSIM by 3.28 points, and training without dose thinning or replacing the convolutional encoder or the whole network with Transformers of similar size lowers all four means; the fully Transformer network lowers simulated amplitude SSIM by 15.17 points.

\textit{Phase output across the $\pm\pi$ branch cut.} The original simulated labels seldom cross the phase boundary, and the scalar and cosine--sine outputs give similar phase SSIM under that condition (Panel~B of Table~\ref{tab:ablation}). We therefore test the two output representations under a shift of the simulated phase reference. With labels shifted across the branch cut (Table~\ref{tab:phase}, Section~\ref{sec:data}), the projected cosine--sine output keeps a per-patch phase SSIM of 69.9\%, compared with 37.2\% for a scalar output with a circular loss, 13.9\% for a min--max target, and 4.9\% for a $\pi\tanh$ output; without the projection it reaches 68.0\%, so the gain comes mainly from the circular representation. Where the label crosses $\pi$, the min--max output fills the bars with blocky patches and the circular-loss output reduces their contrast, whereas the cosine--sine output keeps both edges and contrast (Fig.~\ref{fig:branchcut}). Both cosine--sine variants retain phase contrast across the shifted boundary without a dataset-specific output range.

\subsection{Spectral Analysis, Computational Efficiency, and Discussion}
\label{sec:psd}
We examine the spatial-frequency content of the stitched real-world reconstructions of W using the radially averaged power spectral density (PSD). The spectrum is divided into low ($0$--$\frac{1}{3}$ Nyquist), mid ($\frac{1}{3}$--$\frac{2}{3}$ Nyquist), and high ($\frac{2}{3}$--$1$ Nyquist) frequency bands, with radial weighting applied to each bin.

\begin{figure}[!t]
\centering
\includegraphics[width=\linewidth]{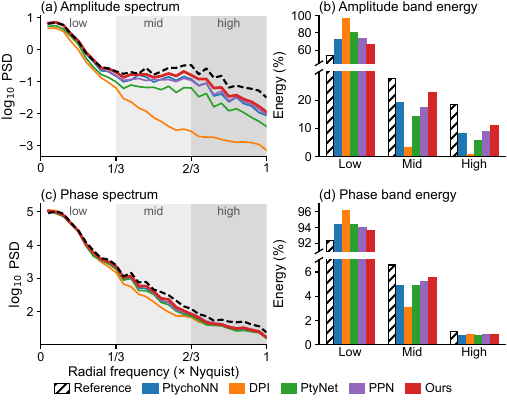}
\caption{Spectra of the stitched real-world reconstructions of W. (a) Amplitude and (c) phase radially averaged power spectral density (PSD); shading marks the low, mid, and high frequency bands, and the dashed line is the iterative reference. (b) Amplitude and (d) phase energy fraction in each band (broken axis). All methods use the same training seed.}
\label{fig:psd}
\end{figure}

In amplitude (Fig.~\ref{fig:psd}(a) and (b)), all networks concentrate more energy in the low band than the iterative reference, but SPLICE-Ptycho retains the largest mid- and high-band shares, 22.6\% and 11.0\%, and its band distribution is the closest to the reference. In phase (Fig.~\ref{fig:psd}(c) and (d)), it retains 5.6\% in the mid band, compared with 3.1\%--5.2\% for the other methods and 6.6\% for the reference.

\begin{figure}[!t]
\centering
\includegraphics[width=\linewidth]{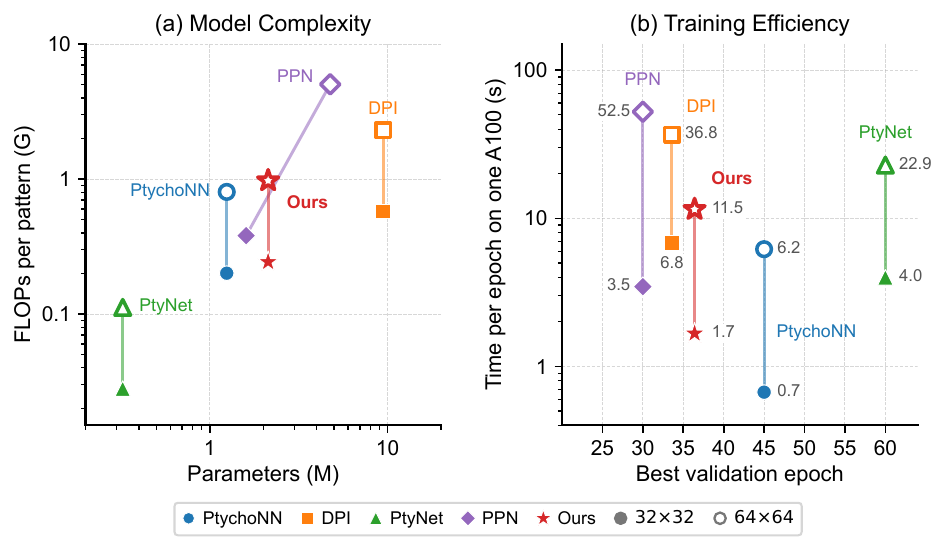}
\caption{Model complexity and training cost for $32{\times}32$ simulated (filled) and $64{\times}64$ real-world (W, open) patterns. (a) Floating-point operations (FLOPs) per pattern versus number of parameters. (b) Training time per epoch on one NVIDIA A100 graphics processing unit (GPU) (median of five epochs after three warm-up epochs) versus the best validation epoch; PtyNet, which has no validation set, is shown at its final epoch. Each method keeps its own training configuration, batch size, and objective, so timings are not batch-size matched.}
\label{fig:effi}
\end{figure}

SPLICE-Ptycho has 2.13\,M parameters, within the range of the baselines (Fig.~\ref{fig:effi}). From $32{\times}32$ to $64{\times}64$ patterns, its floating-point operations (FLOPs) grow by a factor of 4.1, in proportion to the number of detector pixels. Those of PPN grow by a factor of 13.3, to 5.05\,GFLOPs with 4.76\,M parameters, because its patch projection is fully connected and its polar attention acts on every pixel. On one NVIDIA A100 graphics processing unit (GPU), SPLICE-Ptycho reaches its best validation epoch in 58\,s on the simulated data and 6.7\,min on W; only PtychoNN trains faster, and PtyNet, DPI, and PPN take 1.8--4.1 times longer on the simulated and 3.2--3.9 times longer on the real-world data. At inference on one NVIDIA RTX 5080 GPU, SPLICE-Ptycho reconstructs the 3,600 test patterns of W in 0.83\,s, using batches of 256. This corresponds to a batch-averaged time of 0.23\,ms per pattern, including 0.01\,ms for the SPLICE front end.

A convolutional front end trained on raw counts could in principle learn a dataset-specific mapping instead of the fixed transforms of Table~\ref{tab:ablation}. SPLICE provides two operations explicitly: its masks give the encoder a response that depends on where a count is recorded (Section~\ref{sec:res_hdr}), and each lag view brings information from an entire scattering band into the first convolutional layer. Both are parameterized and learned from the training patterns.

The simulated experiments use one specimen, each real-world model is trained and tested on a single scan, and the real-world labels come from iterative reconstruction. SPLICE does not recover clipped detector pixels. Its lag views are computed without probe knowledge but still depend on the probe through the pattern, so new acquisition conditions call for training on patterns recorded under those conditions.

\section{Conclusion}
\label{sec:conclusion}
The direct networks compared here treat a diffraction pattern as an image. SPLICE-Ptycho instead organizes it into learned scattering bands and uses the same bands to set the intensity response of each band and to compute its band-resolved exit-wave autocorrelation, and the detector signals of these bands condition the reconstruction features. On a common PtychoNN backbone, this representation gave higher mean per-patch amplitude and phase SSIM than the raw-count and image-space front ends on simulated data and on scan W, at test doses down to 2\% of full dose. Trained separately on each dataset, SPLICE-Ptycho outperformed four direct reconstruction methods on simulated data and on each of the three real-world X-ray scans. The same principle applies to any measurement that records Fourier intensities directly on a detector. Next steps are training across specimens and probe conditions, and applying SPLICE to coherent diffraction imaging and to 4D-STEM data, where virtual detectors and center-of-mass signals are already standard.

\section*{Data and Code Availability}
The code, pretrained models, and simulation scripts of SPLICE-Ptycho are available at \url{https://github.com/carson-liu/SPLICE-Ptycho}. The real-world data are public: W is part of the PtychoNN data release~\cite{Cherukara2020} (\url{https://huggingface.co/datasets/mcherukara/PtychoNN_data}), and IC2 and TP2 are part of the release of Vong et al.~\cite{Vong2025} (\url{https://doi.org/10.5281/zenodo.16968020}).

\section*{Acknowledgment}
This work was supported by the Australian Government through a Research Training Program (RTP) Scholarship. The authors thank Han Yue for valuable discussions regarding PPN.

\bibliographystyle{IEEEtran}
\bibliography{references}

\end{document}

%% file: tables/table_splice_params.tex
\begin{table}[!t]
\centering
\caption{Learnable Parameters of SPLICE. Each Scalar Is Written as \(\zeta=\zeta^{(0)}e^{\tau_\zeta\tanh\delta_\zeta}\) With \(\delta_\zeta=0\) at Initialization, so It Stays Within a Factor \(e^{\tau_\zeta}\) of Its Initial Value \(\zeta^{(0)}\). The Initial Inner Radius \(b_1^{(0)}\) Lies on a 0.5-Pixel Grid, and the Initial Outer Radius \(b_2^{(0)}\) Is at Least 2 Pixels Larger.}
\label{tab:splice_params}
\scriptsize
\setlength{\tabcolsep}{3pt}
\begin{tabular*}{\columnwidth}{@{\extracolsep{\fill}}lllc@{}}\toprule
\(\zeta\) & Role & Initial value \(\zeta^{(0)}\) & \(\tau_\zeta\) \\ \midrule
\(b_1\) & inner band boundary & radius enclosing 90\% of the energy of \(\bar I\) & 0.5 \\
\(b_2\) & outer band boundary & radius enclosing 99\% of the energy of \(\bar I\) & 0.5 \\
\(w\) & transition width & 0.5 pixels & 1 \\
\(g_k\) & gain of band \(k\) & \(\rho\,I_{\mathrm{sat}}/Q_{99.5}(IM_k)\) & \(\ln2\) \\
\(\omega\) & implicit detector network & last layer zero, others PyTorch default & -- \\ \bottomrule
\end{tabular*}
\end{table}

%% file: tables/table_benchmark.tex
\begin{table*}[!t]
\centering
\caption{Reconstruction Metrics on the Noisy Simulated Test Set (Mean $\pm$ Sample Standard Deviation Over Five Seeds). Ours Is SPLICE-Ptycho. Baselines Use Their Official Preprocessing: Raw Counts (PtychoNN), Square-Root Intensity Normalized to Each Pattern's Maximum (PtyNet), and Min--Max-Normalized Intensity (DPI, PPN). Best Values in Bold.}
\label{tab:benchmark}
\resizebox{\textwidth}{!}{%
\begin{tabular}{@{}lcccccccc@{}}\toprule
 & \multicolumn{4}{c}{Amplitude} & \multicolumn{4}{c}{Phase} \\ \cmidrule(lr){2-5}\cmidrule(lr){6-9}
 & MSE ($\times10^{-2}$)$\downarrow$ & MAE ($\times10^{-1}$)$\downarrow$ & PSNR (dB)$\uparrow$ & SSIM (\%)$\uparrow$ & MSE ($\times10^{-2}$)$\downarrow$ & MAE ($\times10^{-1}$)$\downarrow$ & PSNR (dB)$\uparrow$ & SSIM (\%)$\uparrow$ \\ \midrule
\multicolumn{9}{l}{\textit{Per patch}} \\
PtychoNN & $6.44\pm0.19$ & $0.91\pm0.03$ & $13.80\pm0.22$ & $70.20\pm0.61$ & $1.54\pm0.14$ & $0.91\pm0.07$ & $15.73\pm0.42$ & $59.61\pm1.12$ \\
DPI & $7.41\pm1.13$ & $1.06\pm0.14$ & $12.22\pm0.62$ & $61.42\pm4.07$ & $1.64\pm0.30$ & $0.90\pm0.10$ & $15.20\pm0.80$ & $57.86\pm3.85$ \\
PtyNet & $7.16\pm0.87$ & $1.09\pm0.11$ & $12.68\pm0.50$ & $62.37\pm3.19$ & $1.30\pm0.12$ & $0.83\pm0.05$ & $16.18\pm0.39$ & $54.61\pm2.03$ \\
PPN & $5.82\pm0.36$ & $0.74\pm0.04$ & $13.74\pm0.27$ & $71.87\pm1.51$ & $1.39\pm0.09$ & $0.85\pm0.02$ & $16.02\pm0.31$ & $50.13\pm1.75$ \\
\textbf{Ours} & $\mathbf{4.12\pm0.11}$ & $\mathbf{0.48\pm0.01}$ & $\mathbf{15.98\pm0.38}$ & $\mathbf{81.91\pm0.57}$ & $\mathbf{1.02\pm0.07}$ & $\mathbf{0.73\pm0.03}$ & $\mathbf{17.21\pm0.22}$ & $\mathbf{70.60\pm0.61}$ \\
\midrule
\multicolumn{9}{l}{\textit{Stitched test region}} \\
PtychoNN & $2.73\pm0.03$ & $0.73\pm0.03$ & $15.64\pm0.04$ & $71.24\pm1.37$ & $0.86\pm0.12$ & $0.70\pm0.08$ & $17.01\pm0.61$ & $70.06\pm1.01$ \\
DPI & $3.45\pm0.69$ & $0.89\pm0.13$ & $14.70\pm0.90$ & $64.92\pm3.44$ & $1.07\pm0.27$ & $0.75\pm0.12$ & $16.17\pm1.17$ & $65.90\pm3.36$ \\
PtyNet & $3.25\pm0.44$ & $0.88\pm0.10$ & $14.91\pm0.60$ & $63.92\pm4.77$ & $0.84\pm0.08$ & $0.67\pm0.07$ & $17.13\pm0.40$ & $65.13\pm2.21$ \\
PPN & $2.61\pm0.28$ & $0.61\pm0.04$ & $15.85\pm0.48$ & $73.48\pm1.65$ & $0.69\pm0.08$ & $0.60\pm0.04$ & $18.00\pm0.51$ & $66.69\pm3.08$ \\
\textbf{Ours} & $\mathbf{1.72\pm0.17}$ & $\mathbf{0.39\pm0.02}$ & $\mathbf{17.67\pm0.43}$ & $\mathbf{82.97\pm0.77}$ & $\mathbf{0.50\pm0.06}$ & $\mathbf{0.53\pm0.05}$ & $\mathbf{19.37\pm0.51}$ & $\mathbf{78.94\pm0.83}$ \\
\bottomrule
\end{tabular}}
\end{table*}

%% file: tables/table_real_merged.tex
\begin{table*}[!t]
\centering
\caption{Reconstruction Metrics on the Real-World X-Ray Test Sets W, IC2, and TP2 (Mean $\pm$ Sample Standard Deviation Over Five Seeds). Ours Is SPLICE-Ptycho. PSNR Uses Amplitude and Phase Normalized to the Dataset Range; All Methods Are Stitched From the Central Region of Each Patch. Best Values in Bold.}
\label{tab:real}\label{tab:zenodo}
\resizebox{\textwidth}{!}{%
\begin{tabular}{@{}lcccccccccccc@{}}\toprule
 & \multicolumn{4}{c}{W} & \multicolumn{4}{c}{IC2} & \multicolumn{4}{c}{TP2} \\ \cmidrule(lr){2-5}\cmidrule(lr){6-9}\cmidrule(lr){10-13}
 & \multicolumn{2}{c}{Amplitude} & \multicolumn{2}{c}{Phase} & \multicolumn{2}{c}{Amplitude} & \multicolumn{2}{c}{Phase} & \multicolumn{2}{c}{Amplitude} & \multicolumn{2}{c}{Phase} \\ \cmidrule(lr){2-3}\cmidrule(lr){4-5}\cmidrule(lr){6-7}\cmidrule(lr){8-9}\cmidrule(lr){10-11}\cmidrule(lr){12-13}
 & PSNR (dB)$\uparrow$ & SSIM (\%)$\uparrow$ & PSNR (dB)$\uparrow$ & SSIM (\%)$\uparrow$ & PSNR (dB)$\uparrow$ & SSIM (\%)$\uparrow$ & PSNR (dB)$\uparrow$ & SSIM (\%)$\uparrow$ & PSNR (dB)$\uparrow$ & SSIM (\%)$\uparrow$ & PSNR (dB)$\uparrow$ & SSIM (\%)$\uparrow$ \\ \midrule
\multicolumn{13}{l}{\textit{Per patch}} \\
PtychoNN & $23.16\pm0.05$ & $52.99\pm0.39$ & $19.10\pm0.09$ & $69.35\pm0.20$ & $32.47\pm0.02$ & $72.07\pm0.04$ & $29.07\pm0.10$ & $81.44\pm0.18$ & $28.07\pm0.08$ & $64.91\pm0.20$ & $26.13\pm0.19$ & $81.70\pm0.48$ \\
DPI & $23.51\pm0.29$ & $50.57\pm3.17$ & $19.14\pm0.54$ & $67.14\pm3.33$ & $32.34\pm0.39$ & $72.46\pm1.10$ & $28.73\pm1.24$ & $81.02\pm4.55$ & $27.96\pm0.66$ & $61.54\pm1.59$ & $23.99\pm0.80$ & $74.45\pm2.84$ \\
PtyNet & $23.53\pm0.14$ & $53.05\pm0.58$ & $20.13\pm0.07$ & $70.51\pm0.41$ & $32.59\pm0.09$ & $72.79\pm0.28$ & $29.73\pm0.14$ & $85.41\pm0.36$ & $28.11\pm0.02$ & $64.18\pm0.54$ & $26.07\pm0.33$ & $80.21\pm0.49$ \\
PPN & $23.64\pm0.06$ & $54.39\pm0.23$ & $19.81\pm0.09$ & $69.62\pm0.32$ & $32.48\pm0.69$ & $72.19\pm0.26$ & $29.46\pm0.12$ & $82.28\pm0.56$ & $27.76\pm0.10$ & $59.59\pm0.63$ & $25.32\pm0.19$ & $77.43\pm0.57$ \\
\textbf{Ours} & $\mathbf{23.69\pm0.03}$ & $\mathbf{58.07\pm0.26}$ & $\mathbf{20.27\pm0.08}$ & $\mathbf{74.62\pm0.17}$ & $\mathbf{32.64\pm0.02}$ & $\mathbf{73.24\pm0.10}$ & $\mathbf{30.35\pm0.16}$ & $\mathbf{86.63\pm0.24}$ & $\mathbf{28.40\pm0.38}$ & $\mathbf{66.65\pm0.58}$ & $\mathbf{26.65\pm0.17}$ & $\mathbf{83.68\pm0.23}$ \\
\midrule
\multicolumn{13}{l}{\textit{Stitched test region}} \\
PtychoNN & $23.76\pm0.13$ & $80.26\pm0.55$ & $25.36\pm0.26$ & $89.31\pm0.61$ & $34.06\pm0.04$ & $34.60\pm0.57$ & $32.07\pm0.21$ & $85.44\pm0.44$ & $30.55\pm0.03$ & $67.00\pm0.33$ & $31.75\pm0.39$ & $79.88\pm0.74$ \\
DPI & $20.92\pm1.28$ & $59.81\pm10.81$ & $22.60\pm1.21$ & $81.62\pm3.04$ & $33.62\pm1.09$ & $39.64\pm3.29$ & $31.86\pm1.35$ & $84.59\pm3.97$ & $28.33\pm3.00$ & $59.63\pm3.42$ & $28.70\pm0.93$ & $68.69\pm2.74$ \\
PtyNet & $22.19\pm0.08$ & $72.66\pm2.57$ & $23.80\pm0.78$ & $85.72\pm1.72$ & $34.27\pm0.10$ & $40.61\pm1.12$ & $31.73\pm0.28$ & $87.81\pm0.23$ & $30.27\pm0.08$ & $63.08\pm1.27$ & $30.42\pm0.82$ & $74.71\pm1.78$ \\
PPN & $23.99\pm0.15$ & $80.70\pm0.49$ & $26.13\pm0.21$ & $90.74\pm0.53$ & $34.30\pm0.04$ & $37.73\pm0.44$ & $33.39\pm0.53$ & $90.15\pm0.58$ & $29.89\pm0.18$ & $57.47\pm2.11$ & $31.03\pm0.40$ & $76.83\pm1.02$ \\
\textbf{Ours} & $\mathbf{24.33\pm0.19}$ & $\mathbf{84.07\pm0.29}$ & $\mathbf{26.67\pm0.25}$ & $\mathbf{91.58\pm0.24}$ & $\mathbf{34.42\pm0.09}$ & $\mathbf{46.26\pm1.01}$ & $\mathbf{33.76\pm0.62}$ & $\mathbf{92.17\pm0.20}$ & $\mathbf{31.12\pm0.04}$ & $\mathbf{73.86\pm0.26}$ & $\mathbf{32.49\pm0.34}$ & $\mathbf{81.22\pm1.01}$ \\
\bottomrule
\end{tabular}}
\end{table*}

%% file: tables/table_hdr.tex
\begin{table*}[t]
\centering
\caption{Front Ends on the Fixed PtychoNN Backbone (SSIM in \% and PSNR in dB, Mean $\pm$ Sample Standard Deviation Over Five Seeds). Simulated AD\_LTEM: The Noisy Simulated Test Set of Table~\ref{tab:benchmark}; Real-World W: Sparse Training Sampling. St.: Stitched Test Region; Patch: Per Patch.}
\label{tab:hdr}
\scriptsize
\setlength{\tabcolsep}{1pt}
\begin{tabular*}{\textwidth}{@{\extracolsep{\fill}}lcccccccc@{}}\toprule
& \multicolumn{4}{c}{Simulated AD\_LTEM} & \multicolumn{4}{c}{Real-world W (iterative reference)} \\
\cmidrule(lr){2-5}\cmidrule(l){6-9}
Method & St.\ amp. & St.\ phase & Patch amp. & Patch phase & St.\ amp. & St.\ phase & Patch amp. & Patch phase \\ \midrule
\multicolumn{9}{@{}l}{\textit{SSIM (\%)}$\uparrow$} \\
PtychoNN & 71.24$\pm$1.37 & 70.06$\pm$1.01 & 70.20$\pm$0.61 & 59.61$\pm$1.12 & 77.44$\pm$0.44 & 87.77$\pm$0.61 & 51.97$\pm$0.34 & 66.61$\pm$0.28 \\
PtychoNN + TA-ISP~\cite{Chen2026TAISP} & 73.28$\pm$1.19 & 70.08$\pm$1.38 & 72.91$\pm$0.96 & 59.95$\pm$0.72 & 76.65$\pm$0.49 & 87.63$\pm$0.67 & 52.05$\pm$0.27 & 65.93$\pm$0.52 \\
PtychoNN + Scene-TMO~\cite{Li2025SceneTMO} & 70.47$\pm$1.11 & 67.37$\pm$1.67 & 69.76$\pm$1.93 & 57.40$\pm$1.50 & 76.17$\pm$0.95 & 87.57$\pm$0.71 & 51.45$\pm$0.29 & 64.89$\pm$0.29 \\
\textbf{PtychoNN + SPLICE} & \textbf{76.09$\pm$1.37} & \textbf{70.59$\pm$0.68} & \textbf{76.09$\pm$0.47} & \textbf{62.05$\pm$0.87} & \textbf{80.81$\pm$0.72} & \textbf{90.85$\pm$0.92} & \textbf{54.07$\pm$0.28} & \textbf{69.78$\pm$0.60} \\ \midrule
\multicolumn{9}{@{}l}{\textit{PSNR (dB)}$\uparrow$} \\
PtychoNN & 15.64$\pm$0.04 & 17.01$\pm$0.61 & 13.80$\pm$0.22 & 15.73$\pm$0.42 & 23.19$\pm$0.10 & 25.13$\pm$0.13 & 23.26$\pm$0.06 & 18.41$\pm$0.11 \\
PtychoNN + TA-ISP~\cite{Chen2026TAISP} & 15.61$\pm$0.11 & 17.89$\pm$0.53 & 13.86$\pm$0.15 & 15.91$\pm$0.21 & 23.10$\pm$0.11 & 25.18$\pm$0.17 & 23.35$\pm$0.08 & 18.10$\pm$0.15 \\
PtychoNN + Scene-TMO~\cite{Li2025SceneTMO} & 15.81$\pm$0.20 & 17.32$\pm$0.64 & 13.06$\pm$0.28 & 15.64$\pm$0.35 & 23.05$\pm$0.17 & 24.86$\pm$0.31 & 23.26$\pm$0.07 & 17.93$\pm$0.07 \\
\textbf{PtychoNN + SPLICE} & \textbf{16.29$\pm$0.28} & \textbf{18.15$\pm$0.49} & \textbf{14.21$\pm$0.26} & \textbf{16.24$\pm$0.27} & \textbf{23.93$\pm$0.15} & \textbf{26.06$\pm$0.28} & \textbf{23.53$\pm$0.06} & \textbf{19.07$\pm$0.16} \\
\bottomrule
\end{tabular*}
\end{table*}

%% file: tables/table_ablation.tex
\begin{table}[!t]
\centering
\caption{Input Controls and Ablations. Values Are Mean Per-Patch SSIM (\%) $\pm$ Sample Standard Deviation Over Five Seeds. W Uses Sparse Training Sampling. Panel~A Compares Four Single-Channel Inputs Trained Without FiLM or Dose Thinning, Followed by Ablations of the Views and FiLM in the Full Model. Panel~B Varies the Decoder, Phase Output, or Training. Panel~C Compares Transformer Variants (2.14--2.24\,M Parameters) With the Full Model (2.13\,M).}
\label{tab:ablation}
\scriptsize
\setlength{\tabcolsep}{1.6pt}
\begin{tabular*}{\columnwidth}{@{\extracolsep{\fill}}lcccc@{}}\toprule
& \multicolumn{2}{c}{Simulated} & \multicolumn{2}{c}{Real-world} \\ \cmidrule(lr){2-3}\cmidrule(l){4-5}
Configuration & Amp. & Phase & Amp. & Phase \\ \midrule
\textbf{Full model (ours)} & \textbf{81.91$\pm$0.57} & \textbf{70.60$\pm$0.61} & \textbf{56.66$\pm$0.20} & \textbf{72.46$\pm$0.24} \\ \midrule
\multicolumn{5}{@{}l}{\textit{A. SPLICE and detector conditioning}} \\
Linear (raw counts) & 77.59$\pm$0.44 & 65.21$\pm$0.55 & 54.63$\pm$0.42 & 71.65$\pm$0.32 \\
Logarithm & 78.69$\pm$0.54 & 67.59$\pm$0.78 & 48.99$\pm$0.30 & 55.49$\pm$0.32 \\
Square root & 78.88$\pm$0.80 & 66.86$\pm$0.37 & 52.87$\pm$0.45 & 68.89$\pm$0.91 \\
Power law, $I^{0.1}$ & 73.61$\pm$1.25 & 62.58$\pm$1.44 & 48.56$\pm$0.71 & 55.04$\pm$0.46 \\
$-$ intensity views & 79.30$\pm$1.51 & 69.61$\pm$0.69 & 55.14$\pm$0.25 & 72.08$\pm$0.26 \\
$-$ even and odd lag views & 81.37$\pm$0.44 & 69.56$\pm$0.62 & 55.08$\pm$0.21 & 71.78$\pm$0.36 \\
$-$ odd lag views & 80.88$\pm$0.64 & 69.59$\pm$0.50 & 55.69$\pm$0.21 & 70.82$\pm$0.59 \\
$-$ even lag views & 81.13$\pm$0.40 & 69.67$\pm$0.26 & 54.91$\pm$0.23 & 69.33$\pm$0.37 \\
$-$ FiLM & 81.17$\pm$0.51 & 70.47$\pm$0.78 & 56.24$\pm$0.24 & 72.00$\pm$0.21 \\ \midrule
\multicolumn{5}{@{}l}{\textit{B. Decoder, output, and training}} \\
Shared decoder & 80.64$\pm$1.16 & 69.80$\pm$0.84 & 54.66$\pm$0.34 & 72.34$\pm$0.24 \\
Scalar phase, min--max target & 81.54$\pm$0.42 & 70.12$\pm$0.59 & 56.45$\pm$0.16 & 72.30$\pm$0.19 \\
MSE-only loss & 81.38$\pm$0.53 & 67.32$\pm$1.16 & 54.22$\pm$0.38 & 71.43$\pm$0.17 \\
Without dose thinning & 80.82$\pm$0.79 & 70.11$\pm$0.98 & 55.09$\pm$0.22 & 71.82$\pm$0.20 \\ \midrule
\multicolumn{5}{@{}l}{\textit{C. Backbone architecture}} \\
ViT encoder, CNN decoders & 79.44$\pm$0.51 & 68.24$\pm$1.00 & 54.86$\pm$0.17 & 70.71$\pm$0.36 \\
Fully Transformer network & 66.74$\pm$2.00 & 61.89$\pm$1.40 & 51.99$\pm$0.31 & 70.90$\pm$0.45 \\
\bottomrule
\end{tabular*}
\end{table}